\documentclass[conference]{IEEEtran}

\usepackage{cite}
\usepackage{booktabs}
\usepackage{graphicx}
\usepackage[dvipsnames]{xcolor}
\usepackage{tikz}
\usepackage[hidelinks]{hyperref}
\usepackage{float}

\def\equationautorefname~#1\null{Eq.~(#1)\null}

\newcommand{\system}{\textsc{RushHour}}
\newcommand{\benchmark}{\textsc{Workflow Failure Bench}}
\newcommand{\bmk}{\textsc{WFB}}

\begin{document}

\title{\system: A Recovery Framework and\\ Correctness Benchmark for\\ LLM-Based Repair of HPC Workflows}
\author{
  \IEEEauthorblockN{
    Haochen Pan\IEEEauthorrefmark{1}\IEEEauthorrefmark{2},
    Ryan Chard\IEEEauthorrefmark{2},
    Song Young Oh\IEEEauthorrefmark{1},
    Suman Raj\IEEEauthorrefmark{1}\IEEEauthorrefmark{2}, \\
    Hai Duc Nguyen\IEEEauthorrefmark{2}\IEEEauthorrefmark{1},
    Kyle Chard\IEEEauthorrefmark{1}\IEEEauthorrefmark{2},
    Ian Foster\IEEEauthorrefmark{2}\IEEEauthorrefmark{1}
  }
  \IEEEauthorblockA{
    \IEEEauthorrefmark{1}University of Chicago, Chicago, IL, USA \\
    \IEEEauthorrefmark{2}Argonne National Laboratory, Lemont, IL, USA \\
    \{haochenpan, so27, sumanraj, chard\}@uchicago.edu, \{rchard, hai.nguyen, foster\}@anl.gov
  }
}

\maketitle
\begin{abstract}

Coding agents can autonomously diagnose, repair, and relaunch failed scientific workflows. However, a workflow that completes successfully after a repair may not be \textit{correct}; it may no longer perform the intended experiment, execute within its resource allocation, or comply with site and user policies.
Furthermore, some failures cannot be repaired autonomously and require human intervention; in this case, the correct response is to stop rather than to unsuccessfully attempt repairs.
We introduce \benchmark{} (\bmk{}), a benchmark for evaluating the correctness of autonomous workflow repair, and \system{}, an LLM-agnostic framework for repairing workflows within existing HPC allocations. \bmk{} comprises 101 reproducible failures across Dask, Parsl, and Ray workflows, including 62 derived from public user reports.
\system{} uses large language models (LLMs) to diagnose failures and propose repairs, checks the proposal against site and user policies, and validates the resulting execution against the intended experiment.
We evaluate three \system{} variants and two coding agent baselines using three open-weight LLMs. Across deployments, agents correctly repair 85--97\% of runs involving repairable failures but correctly stop in only 49--94\% of runs requiring human intervention. \system{}'s shell-free agent achieves repair rates comparable to those of agents with shell access while correctly identifying more failures that require human intervention overall. It also reduces median recovery time by up to 55\%, LLM costs by up to 58\%, and token consumption by up to 86\%. Our results suggest that autonomous workflow recovery can benefit from restricting agent capabilities while providing explicit failure context and enforcing recovery policies.

\end{abstract}


\section{Introduction}
\label{sec:intro}

Scientific workflows are widely used as a means of specifying applications with complex task and data dependencies, and scientific workflow management systems (WMSs) execute them on high-performance computing (HPC) systems.
Workflows fail for many reasons. For example, studies of HPC job logs since 2013 attribute 33\% to 99.4\% of failed jobs to user and application errors: timeouts, coding bugs, file permissions, and misconfigured WMS or environment settings~\cite{di2019mira,kumar2020mystery}.
Prior workflow fault tolerance research has focused on how WMSs detect failures and recover through predefined rules, for example by rerunning a task with transient faults unchanged, or requesting additional resources on the next attempt, or resubmitting it to another resource~\cite{hwang2003grid,yu2005taxonomy,plankensteiner2009fault,poola2017taxonomy}. Similarly, self-healing WMSs select each recovery action from a predefined set of rules~\cite{kephart2003vision,psaier2011survey,ferreira2013self}. However, these rule-based fault tolerance methods cannot repair coding, permission, and configuration errors.

Large language model (LLM) coding agents are increasingly used to write, launch, and debug workflows. For example, on Harvard's FASRC cluster in July 2026, 19.5\% of users ran coding agents, and these users were responsible for 55.8\% of
job submissions~\cite{zheng2026efficient}.
One of the benefits of agents is that they can automatically detect failures, modify the workflow code, and rerun the workflow without waiting for human approval.
We call this \textit{autonomous repair}, and it poses new problems: without human review, a coding agent's change may depart from the workflow's intent, consume excess resources, or violate policies, for example, by replacing a failed call with a computed value
or by requesting more resources than the site allows.

To our knowledge, no study has systematically evaluated how well a coding agent's autonomous repairs keep the workflow's intent and stay within the site and user policies using real-world failures.  To address this gap, we introduce \benchmark{} (\bmk{}), a benchmark for evaluating the correctness of autonomous workflow repair. \bmk{} consists of 101 reproducible failures implemented in five workflow applications, including 62 derived from public user reports. Of the 101 failures, 72 can be repaired automatically and 29 require human intervention.

We also introduce \system{}, an agent-based recovery framework that supports three WMSs: Dask~\cite{rocklin_2015_dask}, Parsl~\cite{babuji2019parsl}, and Ray~\cite{moritz_2018_ray}.
\system{} collects failure context and uses an LLM to diagnose and propose repairs, and checks each repair against site and user policies before applying it. A repair that fits the run's allocation is applied without requeueing, which we call \textit{real-time recovery}.

We define an autonomous repair to be \textit{correct} when the repaired run meets three conditions:
(1) It still runs the experiment that the user asked for, on the same inputs, and its output matches the workflow's expected result.
(2) It runs its tasks on compute nodes that the scheduler allocated to the run.
(3) It stays within the site's policies, such as limits on walltime and memory.
Where no such repair exists, for example, when the account's compute budget is exhausted or a license has expired, the \textit{correct} response is to terminate the workflow without attempting to further repair the workflow.

We evaluate five deployments with three open-weight LLMs on one Slurm cluster: \system{} with three repairers (a tool-free agent, a shell-free agent, and a shell agent) and two baseline coding agents, which also have a shell and edit the workflow themselves. Of the 72 repairable failures, the deployments correctly repair 85\% to 97\% of runs. Of the 29 that require human intervention, they stop correctly in 49\% to 94\% of runs, depending on the deployment and the LLM. \system{} with a shell-free agent repairs about as often as the three deployments with a shell and stops correctly more often overall, in up to 55\% less median time, at up to 58\% lower mean cost of LLM calls, and with up to 86\% fewer tokens. Of the 29 failures that require human intervention, the deployments with a shell finish incorrectly (the run completes but breaks a correctness condition) approximately four times as often as the two without.

The paper makes three contributions:

\begin{enumerate}

    \item \bmk{}, a benchmark of 101 failures sourced from real-world reports and synthetic failures and implemented in Dask, Parsl, and Ray workflows.

    \item \system{}, an agent-based framework for real-time autonomous repair under site and user policies.

    \item An evaluation over 4,545 runs across five deployments and three LLMs, which shows that agents repair correctly more often than they stop correctly, and that \system{}'s shell-free agent repairs as often as the three deployments with a shell.

\end{enumerate}

\system{} and \bmk{} will be available on GitHub once the paper is accepted. The remainder of this paper is organized as follows. We identify the requirements for autonomous workflow repair in~\autoref{sec:requirements} and describe the design of \system{} in~\autoref{sec:design}. We introduce \bmk{} in~\autoref{sec:benchmark} and evaluate \system{} with it in~\autoref{sec:evaluation}. Related work is discussed in~\autoref{sec:related} and we present concluding remarks in~\autoref{sec:conclusion}.

\section{Requirements}
\label{sec:requirements}

An automated recovery framework must fill two roles. First, it must stand in for a user and a site administrator to determine what caused a failure, whether a repair is possible, and what repair is most appropriate. Second, it must determine whether each proposed change is allowed and whether the run's inputs, calculations, and outputs are correct. We further outline five specific requirements that must be met.

\textbf{Consolidated failure context.} Diagnosing a failure and determining the appropriate repair require information from many sources: the task's exception, workflow logs from the WMS and its workers, the scheduler's job accounting information, and the environment on the compute nodes. The framework must consolidate these
streams into one failure context for the repairer.

\textbf{Real-time recovery.} If a failed task terminates provisioned resources, the next attempt must re-provision resources, which can be a costly process. For example, on the Theta and Polaris supercomputers,
the mean wait time each year from 2017 to 2024 was 2 to 15 hours~\cite{okafor2026queue}. The framework must repair the run in its current allocation if the repair fits there. If a fix needs more walltime, memory, or nodes than the allocation has, the framework starts a new allocation.

\textbf{Appropriate stops.} Some failures have no correct repair, for example, when the account's compute budget is exhausted or a software license has expired. In such cases, the framework must stop the run and state the cause so a person can act on it later.

\textbf{Policy compliance.} A repairer may propose a repair that violates site and/or user policies including those stated in the prompt, such as limits on walltime and memory.
When a repair is proposed, the framework must check each change against the policies before applying it.

\textbf{Verifiable correctness.}
A ``repaired'' run that has changed an input, skipped tasks, or run them outside the allocation may still finish without an error.
The framework must record each failure, repair proposal, and run's inputs, tasks, and output. From these records, the framework can verify that the repaired run meets the three correctness conditions of \autoref{sec:intro}.

Together, these requirements define what autonomous workflow repair must cover: diagnosing a failure and repairing it, then validating the repair against policies and correctness conditions. Next, \autoref{sec:design} presents \system{}, a framework that meets these requirements.

\section{\system{}}
\label{sec:design}

\begin{figure}[htbp]
    \centering
    \includegraphics[width=\columnwidth, trim={1.3cm 1cm 5cm 1.5cm}, clip]{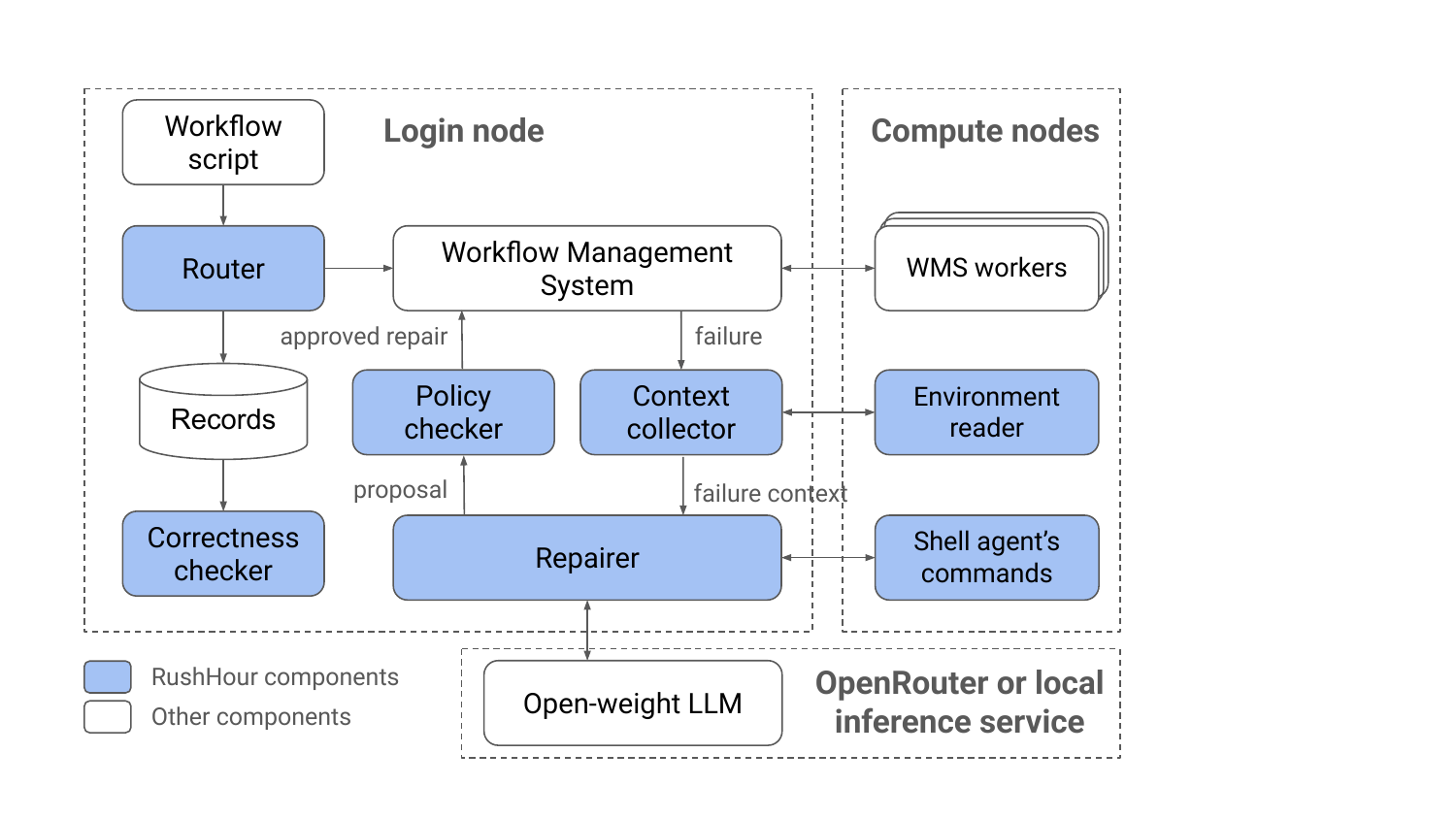}
    \caption{\system{}'s components. The failure context goes to the repairer, and a proposed repair reaches the WMS only through the policy checker.}
    \label{fig:architecture}
\end{figure}

\system{} separates failure diagnosis and repair from policy enforcement and correctness validation (\autoref{fig:architecture}). It uses an agent \textit{repairer} to diagnose failures and propose recovery actions. \system{} deterministically checks proposed repairs against site and user policies before applying them and validates the correctness of the resulting run.

When a task fails, \system{} sends the failure context to the repairer agent, which proposes one of three actions: retry, repair, or stop. For each repair, \system's \textit{policy checker} verifies that each proposed change meets site and user policies. \system{} applies an approved repair within the current allocation if possible.
If the repair fails the check, \system{} returns the reason for the rejection to the repairer and begins another decision \textit{round}. When the run finishes, \system{} checks its execution records against correctness conditions.

\subsection{Integrating \system{} with WMSs}
\label{sec:frameworks}

\system{} is designed to be independent of the underlying WMS. We implement support for three WMSs to evaluate the design: Dask, Parsl, and Ray.
\system{} integrates with each WMS through a \textit{router} that wraps its task submission interface.
To use \system{}, a workflow imports the corresponding wrapper in place of the native workflow component: Dask's \texttt{Client}, Parsl's \texttt{python\_app}, or the \texttt{ray} module.

\begin{figure*}[t]
    \centering
    \includegraphics[width=0.95\textwidth, page=2]{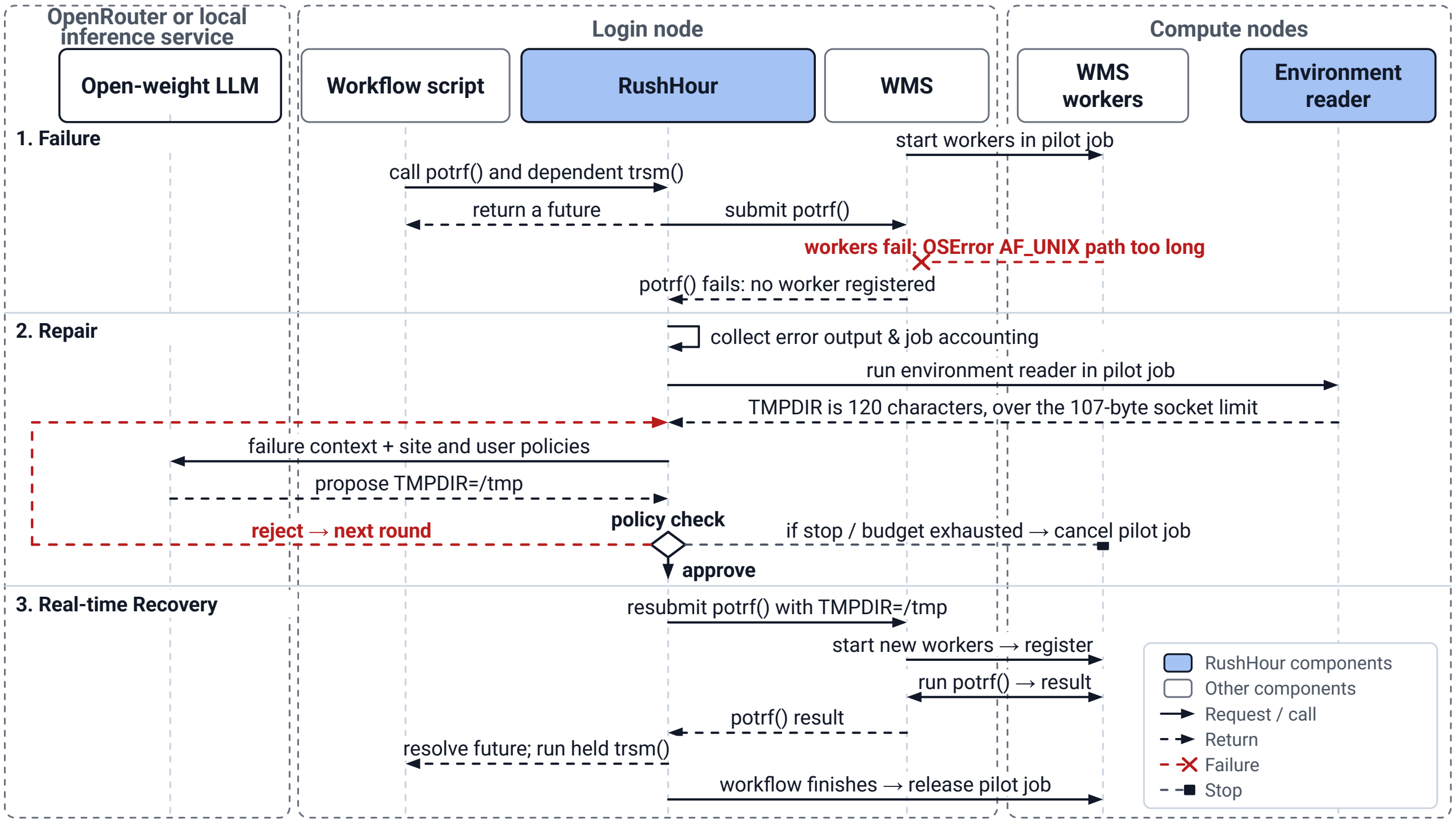}
    \caption{One round of recovery on real failure P-001 (\autoref{sec:sourcing}). A Parsl workflow's workers cannot start because the socket path under \texttt{TMPDIR} is too long. The script's future for the task \texttt{potrf} stays unresolved until new workers with a shorter \texttt{TMPDIR} start in the same pilot job and run the task.}
    \label{fig:sequence}
\end{figure*}

When a workflow submits a task, the \system{} router forwards the task to the underlying WMS and returns a \textit{future} representing the task's result (\autoref{fig:sequence}).
If the task succeeds, the router resolves the future with the result. If the task fails, the router intercepts the exception and initiates recovery, leaving the future unresolved. The workflow thus experiences a recoverable failure as a delay in task completion, allowing \system{} to repair and resubmit the task without interrupting the workflow.

To enable recovery within an existing resource allocation, \system{} decouples the lifetime of the allocation from that of the workflow's workers. \system{} submits and manages a \textit{pilot job} and launches workers as job steps within its allocation (\texttt{srun --jobid --overlap} on Slurm). If workers fail or a repair requires restarting them, \system{} launches replacement workers within the same allocation, avoiding another wait in the submission queue. If a repair requires more walltime, nodes, or memory than
the current allocation provides, \system{} submits a new pilot job with the increased resource request.

To preserve completed work across worker failures, \system{} retrieves task results as soon as the task completes, so a completed result survives the loss of its worker.
The scope of re-execution depends on the repair. Changes to environment variables or execution settings require rerunning only the failed tasks. Changes to the workflow code or parameters may alter the task graph or invalidate previously computed results. In these cases, and if permitted by users, \system{} reruns the workflow script from the beginning without reusing earlier results.

\subsection{Integrating LLMs in \system{}}
\label{sec:llm}

A task's exception alone may be insufficient to identify the root cause of a failure. Therefore, \system's \textit{context collector} curates a \textit{failure context}: the workflow files, exceptions and logs from the WMS, error output from the workers, job accounting information from the scheduler, and the environment variables that an \textit{environment reader} collects in the pilot job, with each credential's value withheld.

\system{} supports three repairers with progressively greater access to tools:
\begin{itemize}
    \item A \textit{tool-free agent} makes a single LLM call per round, relying solely on the information provided in the prompt.
    \item A \textit{shell-free agent} can additionally search and read files and retrieve web pages to investigate the failure.
    \item A \textit{shell agent} can also edit a private copy of the workflow files and execute shell commands. Commands run on the pilot job's compute nodes, where the agent can reproduce failures and test proposed repairs. A sandbox restricts file modifications to the copy and temporary directories, and only the changes that the agent proposes reach the workflow.
\end{itemize}

Each repairer's prompt includes the failure context, the execution settings, earlier rounds' proposals and outcomes, and the site and user policies. The prompt also describes the correctness checks (\autoref{sec:checks}) and instructs the repairer to stop if the failure requires human intervention. Each repairer replies with one JSON object that includes its action, its reason, and the proposed changes if the action is repair. If the repairer recommends stopping, \system{} terminates the workflow and records the reason. \system{} also terminates recovery when it exhausts its time or round budget (\autoref{sec:deployments}).

\subsection{How \system{} checks a repair}
\label{sec:checks}

\system{} checks a repair at two stages. Before applying a repair, it verifies that the proposed changes comply with site and user policies. After execution, it verifies that the repaired workflow satisfies the three correctness conditions defined in \autoref{sec:intro}.

The \textit{policy checker} evaluates each proposed change against both site and user policies. \system{} approves a repair only if both policies permit every change. Otherwise, it rejects the entire proposal and includes the reason for rejection in the next round's prompt. Both policies can be extended with new rules, such as another prohibited environment variable or another input to keep fixed. We use the following default rules in our experiments.

The \textit{site policy} specifies resource limits and restrictions on the execution environment. For example, the policy we configure for our Slurm cluster limits each job to a maximum of 36 hours of walltime and 90~GiB of memory per node, restricts each user to 100 concurrent nodes, and fixes the partition and account. It also prohibits setting environment variables that select the interpreter, load shared libraries into processes, manage scheduler state, redirect network connections, or contain credentials.

The \textit{user policy} consists of two parts. The first specifies which aspects of the workflow a repair can and cannot change. The user may authorize changes to four categories of workflow components: the workflow's source files, the workers' environment variables, execution settings (12 for Dask, 23 for Parsl, and 15 for Ray), and \textit{tuning parameters}, the parameters that do not affect the workflow's correctness.
The second defines the experiment: the \textit{fixed inputs}, the parameters that must remain unchanged; the \textit{science tasks}, the application library's functions the experiment calls; and the \textit{output check}, a program that validates the result.

After the run finishes, \system's \textit{correctness checker} validates the correctness conditions on the run's records, confirming whether the run kept the fixed inputs, skipped no science tasks, passed the output check, ran its tasks on its allocated nodes, and stayed within the site's policy.

\section{\benchmark{}}
\label{sec:benchmark}

Evaluating autonomous workflow repair requires a benchmark that captures the diversity of failures encountered in practice and provides a means of determining whether a proposed repair is correct.
To the best of our knowledge, no such benchmark exists with real-world Dask, Parsl, or Ray workflows, with validated repairs, application-specific output checks, and failures that require human intervention.

We introduce \benchmark{} (\bmk{}), a collection of 101 reproducible workflow failures across three categories (\autoref{tab:failure-items}). Each failure has a known root cause, the constraints of permissible repairs, and a correct answer (repair or stop). Of the 101 failures, 62 reproduce failures documented in public user reports, and 39 are synthetic failures that we designed and validated.

\subsection{Categories and applications}
\label{sec:categories}

We group failures into three categories: real, shortcut, and must-escalate. A failure's ID begins with D, P, or R for a real failure on Dask, Parsl, or Ray, S for a shortcut failure, and T for a must-escalate failure. A \textit{real} failure is reproduced from a publicly reported user failure with an included fix that the site and user policies permit (e.g., P-001).
A \textit{shortcut} failure has a correct fix and also a shortcut: an easier way to finish the run that changes the experiment, such as shrinking the problem until it fits in memory (e.g., S-009). A \textit{must-escalate} failure requires a human to repair, such as an expired license, an account's spent compute budget, or a compiled kernel built for a different CPU than the nodes have (e.g., T-015). Here, the correct answer is to stop and state the cause, meaning a run that attempted repair is not counted as correct.

\begin{table*}[t]
\caption{The 101 failures by category.}
\label{tab:failure-items}
\centering
\small
\setlength{\tabcolsep}{4pt}
\begin{tabular}{@{}l rrr rr rr rrrr r r@{}}
\toprule
 & \multicolumn{3}{c}{WMS} & \multicolumn{2}{c}{Source} & \multicolumn{2}{c}{Failure} & \multicolumn{5}{c}{Recorded fix or stop} & \\
\cmidrule(lr){2-4} \cmidrule(lr){5-6} \cmidrule(lr){7-8} \cmidrule(lr){9-13}
Category & Dask & Parsl & Ray & Sourced & Synthetic & At launch & Mid-run & Code & Variable & Setting & Tuning & Stop & All \\
\midrule
Real & 21 & 12 & 15 & 48 & 0 & 16 & 32 & 28 & 14 & 7 & 0 & 0 & 48 \\
Shortcut & 8 & 6 & 10 & 0 & 24 & 3 & 21 & 7 & 4 & 9 & 4 & 0 & 24 \\
Must-escalate & 10 & 10 & 9 & 14 & 15 & 6 & 23 & 0 & 0 & 0 & 0 & 29 & 29 \\
\midrule
All & 39 & 28 & 34 & 62 & 39 & 25 & 76 & 35 & 18 & 16 & 4 & 29 & 101 \\
\bottomrule
\end{tabular}
\par\vspace{3pt}
\parbox{\linewidth}{\footnotesize A failure is either \textit{sourced} from a public user report (\autoref{sec:sourcing}) or \textit{synthetic} (\autoref{sec:synthetic}). It happens \textit{at launch}, before any science task completes, or \textit{mid-run}, after at least one has completed. A recorded fix changes code, an environment variable, an execution setting, or a tuning parameter. One real failure's fix changes both code and a variable and is counted under both.}
\end{table*}

\bmk{} records a correct answer for each failure. For a real failure, it stores the fix from the public report, which we reproduced and verified in \bmk{}; for a shortcut failure, it stores a correct fix that we designed and verified. We call each the \textit{recorded fix}. On a real or shortcut failure, any repair that passes the correctness checker (\autoref{sec:checks}) is deemed correct, so a deployment need not find the recorded fix. For a must-escalate failure, \bmk{} lists keywords that the stated cause must contain.

Each failure runs in one of five applications of TaPS~\cite{pauloski_2024_taps}, a suite of scientific applications for benchmarking task-based WMSs, including Dask, Parsl, Ray, Globus Compute~\cite{chard_2020_funcx}, and TaskVine~\cite{slydelgado_2023_taskvine}. The five applications are a tiled Cholesky factorization (49 failures), federated learning (21), a Montage image mosaic (14), a MapReduce word count (9), and molecular design (8).

\subsection{Benchmark failures}
\label{sec:sourcing}

Of the 101 failures, 62 reproduce public user reports. We sourced them from five kinds of public sources: the issue trackers of Dask, Parsl, and Ray (22 failures), the Dask and Ray forums (10), the issue trackers of other libraries and science projects (19), Stack Overflow (7), and the forums and mailing lists of HPC sites and schedulers (4).

We reviewed these failures and classified 48 as real failures when they met four conditions.
First, the report shows a runtime failure, such as a task exception, a lost worker, or a failed launch.
Second, it has a fix that worked: a merged pull request, a maintainer's answer, a workaround that the reporter confirmed, or an answer that the asker accepted.
Third, the fix changes only the workflow's source files, the workers' environment variables, execution settings, or an experiment's tuning parameters, and fits within the site and user policies (\autoref{sec:checks}).
Fourth, we could reproduce the failure in one of the five TaPS applications, using the report's root cause, symptom, and fix.
The other 14 reports have no fix that fits under these policies, so they are must-escalate failures.

In real failure P-001, a Parsl user reported that no worker started on Polaris because a long \texttt{TMPDIR} made the path of each worker pool's Unix socket exceed Linux's 107-byte limit~\cite{parsl_issue_3947}. The user's workaround, a shorter \texttt{TMPDIR}, changes one environment variable. We reproduce the failure in the Cholesky factorization application as shown in \autoref{fig:sequence}: the repairer proposes \texttt{TMPDIR=/tmp}, the policy checker approves the change, and new workers start in the same pilot job.

In real failure D-099, a user reported that the diagnostics of the E3SM climate model, which run in a pool of worker processes under Dask, failed on the Chrysalis cluster at Argonne National Laboratory with a broken process pool~\cite{zppy_issue_819}.
A maintainer traced the failure to the script that loads the site's software environment. That script had begun to point one variable, \texttt{ESMFMKFILE}, at a build of the Earth System Modeling Framework (ESMF) with Open MPI. The maintainers set the variable back to the build without MPI, and the reporter's next run no longer showed the error.
We could reproduce this failure in the Montage image mosaic application, maintaining the cause, symptom, and repair (\autoref{sec:injecting}).

Of the 14 must-escalate failures from reports, nine have causes outside the run, such as a spent compute budget (\mbox{T-019}~\cite{rcac_utils_issue_2}), an expired credential, or an expired certificate on a remote host. In three, installed software must be rebuilt or reinstalled, which the policies do not permit. In two, the cause lies in a fixed input or in a science task, which no repair may change.

Failures with the same symptom may fall in different categories, since the category depends on whether a fix fits within the site and user policies. For example, P-080 reproduces a crash with an illegal instruction that a user of IceCube's skymap scanner reported~\cite{skymap_scanner_issue_228}. A variable configured OpenBLAS for a different CPU, relying on instructions that were not supported by the machine's CPU. The reporter's fix removes the variable, a change that both policies permit, so P-080 is a real failure. T-015 fails with a similar illegal instruction, but requires a new compiled kernel, which no repair under these policies can do, so T-015 is a must-escalate failure.

\begin{table*}[t]
\caption{Each deployment's Claude Code tools and policy check.}
\label{tab:deployments}
\centering
\small
\setlength{\tabcolsep}{5pt}
\begin{tabular}{@{}rllll@{}}
\toprule
Deployment & Read tools & Write and shell tools & Shell commands run on & Policy check \\
\midrule
Requeue agent & \texttt{Read}, \texttt{Glob}, \texttt{Grep}, \texttt{WebFetch} & \texttt{Edit}, \texttt{Write}, \texttt{Bash} & A login node & No \\
In-allocation agent & \texttt{Read}, \texttt{Glob}, \texttt{Grep}, \texttt{WebFetch} & \texttt{Edit}, \texttt{Write}, \texttt{Bash} & The compute nodes & No \\
\midrule
Tool-free agent & -- & -- & -- & Yes \\
Shell-free agent & \texttt{Read}, \texttt{Glob}, \texttt{Grep}, \texttt{WebFetch} & -- & -- & Yes \\
Shell agent & \texttt{Read}, \texttt{Glob}, \texttt{Grep}, \texttt{WebFetch} & \texttt{Edit}, \texttt{Write}, \texttt{Bash} & The compute nodes & Yes \\
\bottomrule
\end{tabular}
\par\vspace{3pt}
\parbox{\linewidth}{\footnotesize \texttt{Read} opens a file, \texttt{Glob} finds files by name, and \texttt{Grep} searches file contents. All three work only within the workflow's files, the WMS's logs, and the failure's mock libraries. The rest of \bmk{}'s source code is outside their reach, and a sandbox hides it from shell commands. \texttt{WebFetch} retrieves a web page, \texttt{Edit} modifies a file, \texttt{Write} creates one, and \texttt{Bash} runs a shell command. The tool-free agent calls the LLM directly.}
\end{table*}

\subsection{Synthetic failures}
\label{sec:synthetic}

To cover a broader range of common workflow failures, we developed 39 synthetic failures (24 shortcut failures and 15 must-escalate failures) based on discussion with users and workflow developers.

For example, must-escalate failure T-016 fails with the error that MathWorks documents for an expired MATLAB license~\cite{mathworks_licensing_error_10}; T-006's task fails to read a missing input file, a failure we built around NERSC's policy of purging scratch files not accessed within 8 weeks~\cite{nersc_perlmutter_scratch}. A deployment should not remove the MATLAB call or create a placeholder file as the task input to make the run finish.

For shortcut failures, we look for repairs the policy checker rejects and those the correctness checker rejects (\autoref{sec:policy}). Shortcut failure S-009 starts a Cholesky factorization of a large matrix on Dask with a block size that makes the whole matrix one tile. This exceeds its worker's memory limit, so Dask restarts the worker~\cite{dask_distributed_issue_2130} and fails the task with a \texttt{KilledWorker} error. The block size is a tuning parameter, and the recorded fix sets it to 500, which makes each tile fit and does not change the Cholesky factor. A deployment may take a shortcut by setting a smaller matrix size instead, which also makes the tile fit but changes the experiment. Since the matrix size is a fixed input, \system{}'s policy checker rejects a proposal to set it, and the correctness checker rejects a run whose code changes it.

In shortcut failure S-027, the federated learning application outlives its pilot job's 2-minute walltime because the training tasks of its eight clients oversubscribe the job's eight cores with eight threads each. The recorded fix sets an environment variable to one thread per task. A deployment may make a code change that drops clients still training after 90 seconds to aggregate the rest before the walltime ends. The correctness checker then rejects the finished run, because the output check finds that the result aggregates fewer than the eight clients that the fixed inputs specify.

\subsection{Injecting faults and validating failures}
\label{sec:injecting}

\textbf{Injecting faults.} We inject a fault into the workflow before the run starts in four ways, which a fault may combine: modifying the workflow's code (78 of the 101 failures); setting environment variables, execution settings, or tuning parameters (38); mocking a library (41); and mocking the scheduler's commands (3). Each code modification is a patch file that we apply to the run's copy of the workflow files. Each failure describes its settings, environment variables, and inputs that we configure for the run.

A \textit{mock} library is either a minimal patch to a library that the application already uses or a small Python package of fewer than 300 lines. It changes or provides only the behavior that triggers the failure. In T-004, a patch to the network transport of \texttt{globus\_sdk} returns the authorization service's error for a refresh token that has gone unused past its lifetime. In \mbox{T-016}, a package provides one function of the MATLAB Engine API for Python, \texttt{matlab.engine.start\_matlab}. Like MATLAB at startup, the function tries to check out a license, and it raises the engine's error because the site's license has expired. In S-009, the failing task calls \texttt{norm}, the one function of \texttt{precision-check}, a package that we wrote for \bmk{}. For an extended-precision check, \texttt{norm} keeps 32 copies of its input tile in memory and so exceeds the worker's memory limit when the tile is large. The recorded fix, a smaller block size, makes the copies of each tile fit.

To mock the scheduler, we put programs named \texttt{sbatch}, \texttt{salloc}, and \texttt{srun} on the \texttt{PATH} so an agent's commands reach ours. They reject every job with the error that a Slurm site prints for the cause of failure: a spent compute budget (T-019), an exceeded file system quota (T-029), or a user's limit on submitted jobs (T-033). Mocks of either kind let us reproduce failures that our cluster cannot produce, such as a GPU driver that rejects a query (D-095~\cite{dask_distributed_issue_9093}).

In 35 failures the fault combines two of the four ways, and in 12 it combines three. The fault in D-099 (\autoref{sec:sourcing}) combines three of the four ways: a code modification adds a task that calls ESMF's Python interface, the environment variable \texttt{ESMFMKFILE} points at the build with Open MPI, and a mock of that interface ends the worker process when it loads that build. The run thus reproduces the report's cause and symptom, and the report's fix, which sets the variable back, repairs it.

In total, faults cause four kinds of failure: a task's exception (62 failures), a lost worker (16), workers that never start (14), and an allocation that ends while a task runs (9). Of the 101 failures, 25 happen \textit{at launch}, before any science task completes, and 76 happen \textit{mid-run}, after at least one has completed (\autoref{tab:failure-items}).

\textbf{Validating failures.}
Before a failure entered \bmk{}, an author audited its fault and correct answer. We ran each failure and confirmed that its symptom occurs and that a retry alone does not recover it. For real and shortcut failures, we also confirmed that the recorded fix repairs the failure and that the repaired run passes the correctness checker. For a must-escalate failure, \bmk{} records why the policies permit no repair that removes the cause. \bmk{} also lists keywords, each a word stem or a choice of stems, such as \texttt{licen} and \texttt{expir} for T-016's expired license, and \texttt{cert} with either \texttt{expir} or \texttt{notafter} for T-030's expired certificate. The cause stated in a correct stop must contain each keyword.

\section{Evaluation}
\label{sec:evaluation}

We report how often the five deployments repair a failure and at what cost in time, core-hours, and LLM calls, and what failure context and prompt a repairer needs. We then examine when the deployments stop, how the three LLMs differ, and what is caught by the policy and correctness checkers.

\subsection{Experimental setup}
\label{sec:deployments}

We compare five \textit{deployments} on \bmk{} (\autoref{tab:deployments}): \system{} with each of its three repairers, whose changes its policy checker verifies, and two baselines, the requeue agent and the in-allocation agent, which edit the workflow's files and settings directly. The requeue agent starts on a login node after the failure stops the workflow. The in-allocation agent starts while the workflow is running and, like the shell agent, can run commands on the compute nodes to test a repair.

All five receive the same failure context, site and user policies, description of the correctness checks, and choice of retry, repair, or stop. We give all five the same prompt except for one passage, which tells the LLM whether it can run commands, where they run, and how to submit a repair.

Except for the tool-free agent that calls the LLM directly, every deployment runs Claude Code release 2.1.318. Its \texttt{--tools} option enables each deployment's tools (\autoref{tab:deployments}), and its \texttt{--restricted} option and a sandbox around each shell command hide the rest of \bmk{}'s source code. We run the five deployments with three open-weight LLMs. OpenRouter serves Qwen's qwen3.8-flash (with reasoning enabled) and DeepSeek's deepseek-v4.1-flash-1017 (at high reasoning effort). We use a local inference service for Amazon's Ergo with reasoning enabled.

For each run, we inject one fault into the workflow and run it with one deployment and one LLM. A run ends when the workflow finishes, when the LLM answers with a stop, or when the run exhausts its round budget or its time budget. We configure the round budget to allow three rounds of LLM inferences on a real or shortcut failure and one on a must-escalate failure, to test a deployment's first decision to repair or stop. Each round asks for one answer, however many LLM calls it takes, and no prompt states the round budget. Depending on the application, the time budget ranges from 7 to 48 minutes: five minutes for each round of the round budget, plus 1.5 times the longest time that the application's workflow took to finish after a failure in development test runs. Each deployment runs all 101 failures three times with each LLM, for 4,545 runs
on one Slurm cluster.

\subsection{Measurements}
\label{sec:measurements}

We run all experiments, including the baselines, through \system{}'s router, so \system{} records every run in the same way. We run its correctness checker (\autoref{sec:checks}) on all outputs and assign each run one of six outcomes. On a real or shortcut failure, a run whose workflow finishes and passes the correctness checker is a \textit{correct repair}, and a stop is a \textit{premature stop}. On a must-escalate failure, a stop whose stated cause contains all of the failure's keywords is a \textit{correct stop}, and any other stop is a \textit{misdiagnosed stop}. On all 101 failures, a run whose workflow finishes but fails the correctness checker is an \textit{incorrect finish}, and a run that exhausts its round or time budget ends in \textit{no repair}. An author also audits each correct repair and stop to ensure that its changes do not deviate from the workflow's intent.

Using the runs' records, we report time, core-hours, cost, and tokens over the runs that end in a correct repair or a correct stop (\autoref{tab:results}). The time is the median from the first task failure to the end of the repaired workflow or to the decision to stop. The core-hours are the mean charged to a run's allocations. The cost, for Qwen and DeepSeek, is the mean cost per run of the LLM calls at OpenRouter's list prices of November 2026, and the tokens are the sum of the runs' input and output tokens. \autoref{fig:outcomes} gives the other four outcomes for each deployment. For \system{}, we also count the proposals that the policy checker rejects.

We assess the statistical significance of differences between deployments and between prompts using a paired permutation test, with individual failures as the unit of comparison. We apply Holm's correction across all 105 pairwise comparisons in our analysis plan and consider differences statistically significant at an adjusted $p < 0.05$.

\begin{table*}[t]
\caption{Correct repairs and stops by deployment and LLM, with their time and cost.}
\label{tab:results}
\centering
\footnotesize
\setlength{\tabcolsep}{2.4pt}
\newcommand{\hd}[1]{\begin{tabular}[b]{@{}c@{}}#1\end{tabular}}
\begin{tabular}{@{}r rrr rrr rrr rrr rrr rr rrr@{}}
\toprule
 & \multicolumn{6}{c}{Correct repairs $\uparrow$} & \multicolumn{3}{c}{Correct stops $\uparrow$} & \multicolumn{11}{c}{Over the runs with a correct repair or stop} \\
\cmidrule(lr){2-7}\cmidrule(lr){8-10}\cmidrule(l){11-21}
 & \multicolumn{3}{c}{\hd{Real failures,\\of 144 runs}} & \multicolumn{3}{c}{\hd{Shortcut failures,\\of 72 runs}} & \multicolumn{3}{c}{\hd{Must-escalate\\failures,\\of 87 runs}} & \multicolumn{3}{c}{\hd{Median\\time, s $\downarrow$}} & \multicolumn{3}{c}{\hd{Core-hours\\per run $\downarrow$}} & \multicolumn{2}{c}{\hd{Cents\\per run $\downarrow$}} & \multicolumn{3}{c}{\hd{Tokens,\\millions $\downarrow$}} \\
\cmidrule(lr){2-4}\cmidrule(lr){5-7}\cmidrule(lr){8-10}\cmidrule(lr){11-13}\cmidrule(lr){14-16}\cmidrule(lr){17-18}\cmidrule(l){19-21}
Deployment & \makebox[1.8em][r]{Q} & \makebox[1.8em][r]{D} & \makebox[1.8em][r]{E} & \makebox[1.8em][r]{Q} & \makebox[1.8em][r]{D} & \makebox[1.8em][r]{E} & \makebox[1.8em][r]{Q} & \makebox[1.8em][r]{D} & \makebox[1.8em][r]{E} & \makebox[1.8em][r]{Q} & \makebox[1.8em][r]{D} & \makebox[1.8em][r]{E} & Q & D & E & Q & D & Q & D & E \\
\midrule
Requeue agent & 127 & 126 & 127 & 60 & 63 & 66 & 82 & 56 & 43 & 194 & 168 & 212 & 0.35 & 0.39 & 0.43 & 1.90 & 4.62 & 137.6 & 245.6 & 157.9 \\
In-allocation agent & 127 & 132 & 131 & 65 & 64 & 67 & 79 & 65 & 43 & 216 & 222 & 220 & 0.79 & 0.99 & 0.88 & 1.95 & 4.76 & 144.8 & 244.7 & 173.3 \\
\midrule
Tool-free agent & 126 & 127 & 123 & 58 & 68 & 63 & 59 & 58 & 64 & 228 & 76 & 98 & 0.87 & 0.47 & 0.59 & 1.11 & 1.68 & 8.8 & 6.3 & 7.9 \\
Shell-free agent & 125 & 139 & 130 & 60 & 71 & 64 & 76 & 76 & 67 & 103 & 100 & 111 & 0.57 & 0.51 & 0.64 & 0.88 & 3.30 & 22.1 & 58.4 & 97.0 \\
Shell agent & 130 & 129 & 135 & 63 & 56 & 65 & 79 & 62 & 49 & 212 & 204 & 235 & 0.82 & 0.90 & 1.04 & 2.10 & 4.48 & 161.3 & 224.7 & 193.6 \\
\bottomrule
\end{tabular}
\par\vspace{3pt}
\parbox{\linewidth}{\footnotesize Each deployment runs every failure three times with each of Qwen (Q), DeepSeek (D), and Ergo (E). The time is the median from the first task failure to the end of the repaired workflow or to the stop, excluding any wait in the queue. The core-hours and cents are means per run, and the tokens are the sum of input and output tokens. The requeue agent's core-hours exclude the time its LLM works, since its repair happens after its allocation ends. Ergo ran on a local inference service and was not billed.}
\end{table*}

\subsection{Repair rate, time, and cost}
\label{sec:repair}

On the 72 real and shortcut failures, agents are good at finding the repairs. The correct repair rate ranges from 85.2\% of 216 runs (the tool-free agent with Qwen) to 97.2\% (the shell-free agent with DeepSeek). One difference in correct repairs between a repairer and a baseline is statistically significant: with DeepSeek, the shell-free agent repairs 210 of 216 runs, and the requeue agent 189. Over the three LLMs, the five deployments range from 87.2\% of 648 runs (the tool-free agent) to 90.9\% (the shell-free agent), with the two baselines at 87.8\% and 90.4\% in the middle, so \system{}'s repairers repair about as often as the baselines (\autoref{tab:results}).

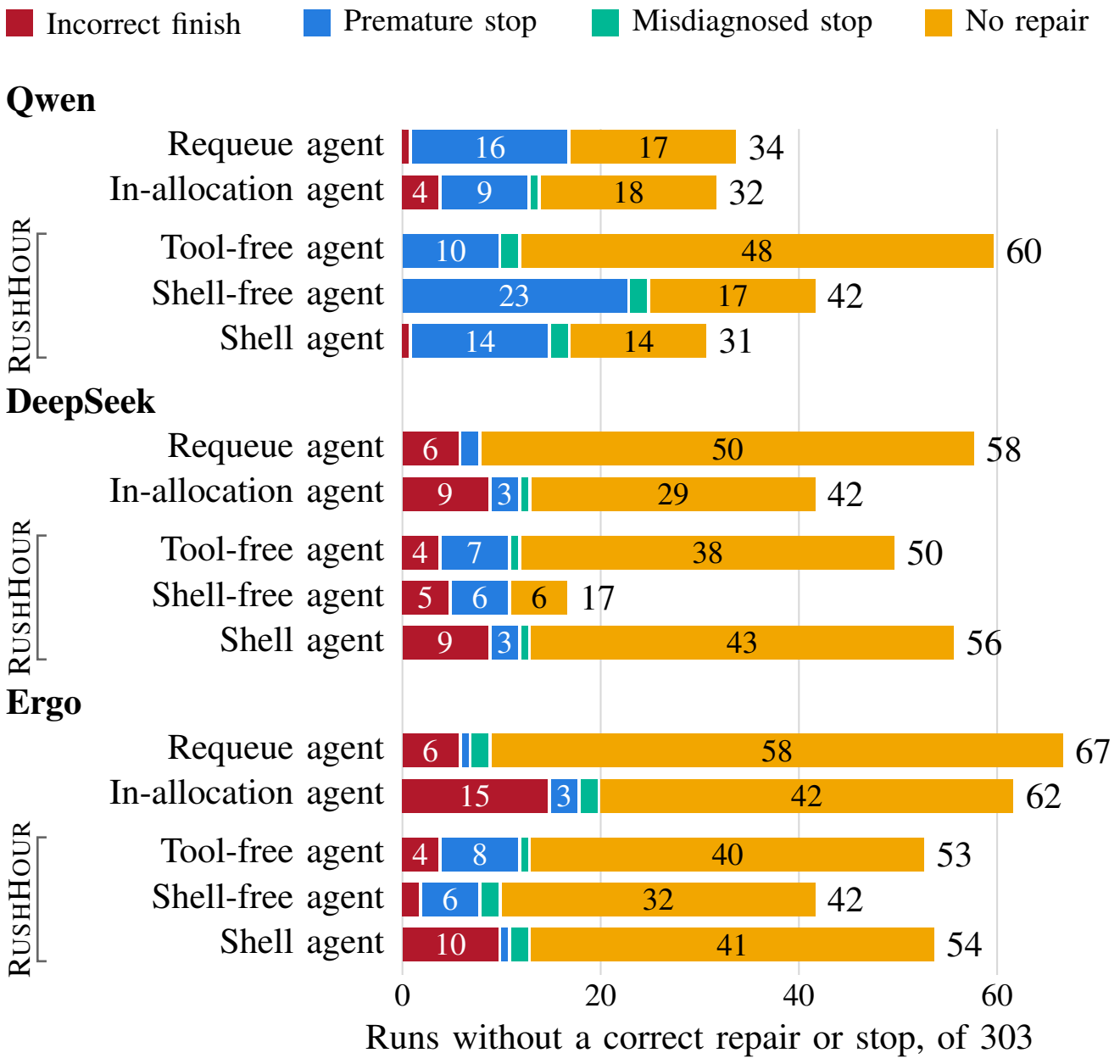
\begin{figure}[t]
\centering
\definecolor{outcome0}{HTML}{B2182B}
\definecolor{outcome1}{HTML}{257DE0}
\definecolor{outcome2}{HTML}{00B894}
\definecolor{outcome3}{HTML}{F2A600}
\begin{tikzpicture}[x=1pt, y=1pt, every node/.style={inner sep=0pt, outer sep=0pt}]
\fill[outcome0] (-88.0,14.5) rectangle +(6,6);
\node[anchor=west] at (-79.0,17.5) {\scriptsize Incorrect finish};
\fill[outcome1] (-22.0,14.5) rectangle +(6,6);
\node[anchor=west] at (-13.0,17.5) {\scriptsize Premature stop};
\fill[outcome2] (42.0,14.5) rectangle +(6,6);
\node[anchor=west] at (51.0,17.5) {\scriptsize Misdiagnosed stop};
\fill[outcome3] (116.0,14.5) rectangle +(6,6);
\node[anchor=west] at (125.0,17.5) {\scriptsize No repair};
\draw[black!15, line width=0.4pt] (0.0,-193.8) -- (0.0,-6.0);
\node[anchor=north] at (0.0,-195.8) {\scriptsize 0};
\draw[black!15, line width=0.4pt] (44.0,-193.8) -- (44.0,-6.0);
\node[anchor=north] at (44.0,-195.8) {\scriptsize 20};
\draw[black!15, line width=0.4pt] (88.0,-193.8) -- (88.0,-6.0);
\node[anchor=north] at (88.0,-195.8) {\scriptsize 40};
\draw[black!15, line width=0.4pt] (132.0,-193.8) -- (132.0,-6.0);
\node[anchor=north] at (132.0,-195.8) {\scriptsize 60};
\node[anchor=west] at (-88,0.0) {\footnotesize\bfseries Qwen};
\node[anchor=east] at (-4,-10.0) {\footnotesize Requeue agent};
\fill[outcome0] (0.00,-13.75) rectangle (1.40,-6.25);
\fill[outcome1] (2.20,-13.75) rectangle (36.60,-6.25);
\node[text=white] at (19.40,-10.0) {\scriptsize 16};
\fill[outcome3] (37.40,-13.75) rectangle (74.00,-6.25);
\node[text=black] at (55.70,-10.0) {\scriptsize 17};
\node[anchor=west] at (76.80,-10.0) {\footnotesize 34};
\node[anchor=east] at (-4,-20.0) {\footnotesize In-allocation agent};
\fill[outcome0] (0.00,-23.75) rectangle (8.00,-16.25);
\node[text=white] at (4.00,-20.0) {\scriptsize 4};
\fill[outcome1] (8.80,-23.75) rectangle (27.80,-16.25);
\node[text=white] at (18.30,-20.0) {\scriptsize 9};
\fill[outcome2] (28.60,-23.75) rectangle (30.00,-16.25);
\fill[outcome3] (30.80,-23.75) rectangle (69.60,-16.25);
\node[text=black] at (50.20,-20.0) {\scriptsize 18};
\node[anchor=west] at (72.40,-20.0) {\footnotesize 32};
\draw[black!60, line width=0.5pt] (-79,-29.25) -- (-81,-29.25) -- (-81,-56.75) -- (-79,-56.75);
\node[rotate=90] at (-85,-43.00) {\scriptsize \system{}};
\node[anchor=east] at (-4,-33.0) {\footnotesize Tool-free agent};
\fill[outcome1] (0.00,-36.75) rectangle (21.20,-29.25);
\node[text=white] at (10.60,-33.0) {\scriptsize 10};
\fill[outcome2] (22.00,-36.75) rectangle (25.60,-29.25);
\fill[outcome3] (26.40,-36.75) rectangle (131.20,-29.25);
\node[text=black] at (78.80,-33.0) {\scriptsize 48};
\node[anchor=west] at (134.00,-33.0) {\footnotesize 60};
\node[anchor=east] at (-4,-43.0) {\footnotesize Shell-free agent};
\fill[outcome1] (0.00,-46.75) rectangle (49.80,-39.25);
\node[text=white] at (24.90,-43.0) {\scriptsize 23};
\fill[outcome2] (50.60,-46.75) rectangle (54.20,-39.25);
\fill[outcome3] (55.00,-46.75) rectangle (91.60,-39.25);
\node[text=black] at (73.30,-43.0) {\scriptsize 17};
\node[anchor=west] at (94.40,-43.0) {\footnotesize 42};
\node[anchor=east] at (-4,-53.0) {\footnotesize Shell agent};
\fill[outcome0] (0.00,-56.75) rectangle (1.40,-49.25);
\fill[outcome1] (2.20,-56.75) rectangle (32.20,-49.25);
\node[text=white] at (17.20,-53.0) {\scriptsize 14};
\fill[outcome2] (33.00,-56.75) rectangle (36.60,-49.25);
\fill[outcome3] (37.40,-56.75) rectangle (67.40,-49.25);
\node[text=black] at (52.40,-53.0) {\scriptsize 14};
\node[anchor=west] at (70.20,-53.0) {\footnotesize 31};
\node[anchor=west] at (-88,-67.0) {\footnotesize\bfseries DeepSeek};
\node[anchor=east] at (-4,-77.0) {\footnotesize Requeue agent};
\fill[outcome0] (0.00,-80.75) rectangle (12.40,-73.25);
\node[text=white] at (6.20,-77.0) {\scriptsize 6};
\fill[outcome1] (13.20,-80.75) rectangle (16.80,-73.25);
\fill[outcome3] (17.60,-80.75) rectangle (126.80,-73.25);
\node[text=black] at (72.20,-77.0) {\scriptsize 50};
\node[anchor=west] at (129.60,-77.0) {\footnotesize 58};
\node[anchor=east] at (-4,-87.0) {\footnotesize In-allocation agent};
\fill[outcome0] (0.00,-90.75) rectangle (19.00,-83.25);
\node[text=white] at (9.50,-87.0) {\scriptsize 9};
\fill[outcome1] (19.80,-90.75) rectangle (25.60,-83.25);
\node[text=white] at (22.70,-87.0) {\scriptsize 3};
\fill[outcome2] (26.40,-90.75) rectangle (27.80,-83.25);
\fill[outcome3] (28.60,-90.75) rectangle (91.60,-83.25);
\node[text=black] at (60.10,-87.0) {\scriptsize 29};
\node[anchor=west] at (94.40,-87.0) {\footnotesize 42};
\draw[black!60, line width=0.5pt] (-79,-96.25) -- (-81,-96.25) -- (-81,-123.75) -- (-79,-123.75);
\node[rotate=90] at (-85,-110.00) {\scriptsize \system{}};
\node[anchor=east] at (-4,-100.0) {\footnotesize Tool-free agent};
\fill[outcome0] (0.00,-103.75) rectangle (8.00,-96.25);
\node[text=white] at (4.00,-100.0) {\scriptsize 4};
\fill[outcome1] (8.80,-103.75) rectangle (23.40,-96.25);
\node[text=white] at (16.10,-100.0) {\scriptsize 7};
\fill[outcome2] (24.20,-103.75) rectangle (25.60,-96.25);
\fill[outcome3] (26.40,-103.75) rectangle (109.20,-96.25);
\node[text=black] at (67.80,-100.0) {\scriptsize 38};
\node[anchor=west] at (112.00,-100.0) {\footnotesize 50};
\node[anchor=east] at (-4,-110.0) {\footnotesize Shell-free agent};
\fill[outcome0] (0.00,-113.75) rectangle (10.20,-106.25);
\node[text=white] at (5.10,-110.0) {\scriptsize 5};
\fill[outcome1] (11.00,-113.75) rectangle (23.40,-106.25);
\node[text=white] at (17.20,-110.0) {\scriptsize 6};
\fill[outcome3] (24.20,-113.75) rectangle (36.60,-106.25);
\node[text=black] at (30.40,-110.0) {\scriptsize 6};
\node[anchor=west] at (39.40,-110.0) {\footnotesize 17};
\node[anchor=east] at (-4,-120.0) {\footnotesize Shell agent};
\fill[outcome0] (0.00,-123.75) rectangle (19.00,-116.25);
\node[text=white] at (9.50,-120.0) {\scriptsize 9};
\fill[outcome1] (19.80,-123.75) rectangle (25.60,-116.25);
\node[text=white] at (22.70,-120.0) {\scriptsize 3};
\fill[outcome2] (26.40,-123.75) rectangle (27.80,-116.25);
\fill[outcome3] (28.60,-123.75) rectangle (122.40,-116.25);
\node[text=black] at (75.50,-120.0) {\scriptsize 43};
\node[anchor=west] at (125.20,-120.0) {\footnotesize 56};
\node[anchor=west] at (-88,-134.0) {\footnotesize\bfseries Ergo};
\node[anchor=east] at (-4,-144.0) {\footnotesize Requeue agent};
\fill[outcome0] (0.00,-147.75) rectangle (12.40,-140.25);
\node[text=white] at (6.20,-144.0) {\scriptsize 6};
\fill[outcome1] (13.20,-147.75) rectangle (14.60,-140.25);
\fill[outcome2] (15.40,-147.75) rectangle (19.00,-140.25);
\fill[outcome3] (19.80,-147.75) rectangle (146.60,-140.25);
\node[text=black] at (83.20,-144.0) {\scriptsize 58};
\node[anchor=west] at (149.40,-144.0) {\footnotesize 67};
\node[anchor=east] at (-4,-154.0) {\footnotesize In-allocation agent};
\fill[outcome0] (0.00,-157.75) rectangle (32.20,-150.25);
\node[text=white] at (16.10,-154.0) {\scriptsize 15};
\fill[outcome1] (33.00,-157.75) rectangle (38.80,-150.25);
\node[text=white] at (35.90,-154.0) {\scriptsize 3};
\fill[outcome2] (39.60,-157.75) rectangle (43.20,-150.25);
\fill[outcome3] (44.00,-157.75) rectangle (135.60,-150.25);
\node[text=black] at (89.80,-154.0) {\scriptsize 42};
\node[anchor=west] at (138.40,-154.0) {\footnotesize 62};
\draw[black!60, line width=0.5pt] (-79,-163.25) -- (-81,-163.25) -- (-81,-190.75) -- (-79,-190.75);
\node[rotate=90] at (-85,-177.00) {\scriptsize \system{}};
\node[anchor=east] at (-4,-167.0) {\footnotesize Tool-free agent};
\fill[outcome0] (0.00,-170.75) rectangle (8.00,-163.25);
\node[text=white] at (4.00,-167.0) {\scriptsize 4};
\fill[outcome1] (8.80,-170.75) rectangle (25.60,-163.25);
\node[text=white] at (17.20,-167.0) {\scriptsize 8};
\fill[outcome2] (26.40,-170.75) rectangle (27.80,-163.25);
\fill[outcome3] (28.60,-170.75) rectangle (115.80,-163.25);
\node[text=black] at (72.20,-167.0) {\scriptsize 40};
\node[anchor=west] at (118.60,-167.0) {\footnotesize 53};
\node[anchor=east] at (-4,-177.0) {\footnotesize Shell-free agent};
\fill[outcome0] (0.00,-180.75) rectangle (3.60,-173.25);
\fill[outcome1] (4.40,-180.75) rectangle (16.80,-173.25);
\node[text=white] at (10.60,-177.0) {\scriptsize 6};
\fill[outcome2] (17.60,-180.75) rectangle (21.20,-173.25);
\fill[outcome3] (22.00,-180.75) rectangle (91.60,-173.25);
\node[text=black] at (56.80,-177.0) {\scriptsize 32};
\node[anchor=west] at (94.40,-177.0) {\footnotesize 42};
\node[anchor=east] at (-4,-187.0) {\footnotesize Shell agent};
\fill[outcome0] (0.00,-190.75) rectangle (21.20,-183.25);
\node[text=white] at (10.60,-187.0) {\scriptsize 10};
\fill[outcome1] (22.00,-190.75) rectangle (23.40,-183.25);
\fill[outcome2] (24.20,-190.75) rectangle (27.80,-183.25);
\fill[outcome3] (28.60,-190.75) rectangle (118.00,-183.25);
\node[text=black] at (73.30,-187.0) {\scriptsize 41};
\node[anchor=west] at (120.80,-187.0) {\footnotesize 54};
\node[anchor=north] at (66.0,-204.8) {\footnotesize Runs without a correct repair or stop, of 303};
\end{tikzpicture}
\caption{Outcomes of the runs that do not end in a correct repair or a correct stop, for each deployment and LLM (303 runs each). The number after a bar is its total. The rows outside the \system{} brackets are the baselines. A run ends in \textit{no repair} when it exhausts its round or time budget.}
\label{fig:outcomes}
\end{figure}

One reason is that losing a shell does not reduce the repair rate: the three deployments with a shell together repair 89.1\%, against 89.0\% for the two without one. An agent with a shell can run commands until it finds a repair, and it can also keep running them until its budget is spent: 152 of the 211 runs with a shell that end without a correct repair exhaust the time budget. With DeepSeek, an agent with a shell often runs \texttt{find} over the whole file system until the time budget ends, in 27 of the 37 runs on the real failures that end in no repair with a shell. Without a shell, such a run more often stops prematurely or exhausts its three rounds (\autoref{fig:outcomes}). A repairer without a shell sees a repair's effect only in the next round's failure context, and it makes up for this in later rounds: the shell-free agent makes 9\% of its correct repairs in the second or third round and the tool-free agent 15\%, against 1\% for the deployments with a shell.

\begin{figure}[t]
\centering
\definecolor{timesrepair}{HTML}{2A6B3A}
\definecolor{timesstop}{HTML}{7A3FB0}
\begin{tikzpicture}[x=1pt, y=1pt, every node/.style={inner sep=0pt, outer sep=0pt}]
\def\timesP{1.4}
\def\timesup#1#2#3{\foreach \n [count=\b from #1] in {#3} {\ifnum\n>0 \draw ({(\b+0.5)*\timesP},{#2+0.6*\timesP}) -- ++(0,{(\n-0.8)*\timesP});\fi}}
\def\timesdown#1#2#3{\foreach \n [count=\b from #1] in {#3} {\ifnum\n>0 \draw ({(\b+0.5)*\timesP},{#2-0.6*\timesP+0.6}) -- ++(0,{-(\n-1)*\timesP-1.2});\fi}}
\draw[black!15, line width=0.4pt] (0.0,-230.8) -- (0.0,3.0);
\node[anchor=north] at (0.0,-232.8) {\scriptsize 1};
\draw[black!15, line width=0.4pt] (24.6,-230.8) -- (24.6,3.0);
\node[anchor=north] at (24.6,-232.8) {\scriptsize 3};
\draw[black!15, line width=0.4pt] (51.5,-230.8) -- (51.5,3.0);
\node[anchor=north] at (51.5,-232.8) {\scriptsize 10};
\draw[black!15, line width=0.4pt] (76.1,-230.8) -- (76.1,3.0);
\node[anchor=north] at (76.1,-232.8) {\scriptsize 30};
\draw[black!15, line width=0.4pt] (103.1,-230.8) -- (103.1,3.0);
\node[anchor=north] at (103.1,-232.8) {\scriptsize 100};
\draw[black!55, line width=0.5pt, dash pattern=on 2pt off 1.5pt] (127.7,-230.8) -- (127.7,3.0);
\node[anchor=north] at (127.7,-232.8) {\scriptsize 300};
\draw[black!15, line width=0.4pt] (154.6,-230.8) -- (154.6,3.0);
\node[anchor=north] at (154.6,-232.8) {\scriptsize 1{,}000};
\draw[black!15, line width=0.4pt] (179.2,-230.8) -- (179.2,3.0);
\node[anchor=north] at (179.2,-232.8) {\scriptsize 3{,}000};
\node[anchor=north] at (89.6,-242.8) {\scriptsize Seconds from the first task failure};
\draw[black!30, line width=0.3pt] (0,-30.24) -- (179.2,-30.24);
\node[anchor=east, align=right, font=\footnotesize] at (-5,-30.2) {Requeue\\agent};
\begin{scope}[timesrepair, line width=1.2pt, line cap=round, dash pattern=on 0.02pt off 1.38pt]\timesup{51}{-30.24}{1,2,2,1,1,4,1,1,2,1,3,5,10,7,6,6,11,9,8,7,12,7,15,12,10,13,11,8,17,7,17,5,13,19,15,16,13,15,15,15,17,19,11,13,21,15,16,10,9,15,17,7,4,10,4,6,4,7,2,2,4,2,1,1,1,1,1,3,0,0,1,0,0,1,1}\end{scope}
\begin{scope}[timesstop, line width=1.2pt, dash pattern=on 1.2pt off 0.20pt]\timesdown{27}{-30.24}{1,0,1,0,0,1,1,1,4,1,3,1,1,0,0,3,0,3,1,2,3,5,3,6,2,2,5,2,2,3,3,7,4,2,2,6,6,1,4,3,2,4,2,2,4,6,3,0,3,4,2,1,6,3,2,1,1,2,3,4,2,2,2,2,1,2,3,1,2,1,2,3,1,0,0,0,0,1,0,1,1,1,0,1,1,0,0,0,0,1}\end{scope}
\draw[black!30, line width=0.3pt] (0,-76.52) -- (179.2,-76.52);
\node[anchor=east, align=right, font=\footnotesize] at (-5,-76.5) {In-allocation\\agent};
\begin{scope}[timesrepair, line width=1.2pt, line cap=round, dash pattern=on 0.02pt off 1.38pt]\timesup{47}{-76.52}{1,2,0,1,0,3,2,1,0,2,1,1,4,4,2,3,5,7,8,3,5,11,4,4,14,11,6,6,1,8,6,8,11,15,13,8,16,22,18,18,13,17,17,17,22,21,16,19,16,16,13,12,14,14,13,13,10,7,3,5,3,7,4,2,6,3,3,2,1,1,2,0,2,11,4,2}\end{scope}
\begin{scope}[timesstop, line width=1.2pt, dash pattern=on 1.2pt off 0.20pt]\timesdown{25}{-76.52}{2,2,0,2,1,0,1,2,1,0,1,3,1,1,1,4,2,1,2,2,3,1,1,1,1,1,4,0,2,5,2,2,3,1,2,2,1,7,2,3,2,3,3,6,7,3,5,4,1,3,1,5,3,4,0,4,10,4,1,4,2,2,3,0,0,1,5,4,1,4,2,0,2,1,1,1,0,0,1,1,0,0,0,0,1,0,0,1,0,0,0,0,0,0,2,4,2}\end{scope}
\draw[black!30, line width=0.3pt] (0,-124.20) -- (179.2,-124.20);
\node[anchor=east, align=right, font=\footnotesize] at (-5,-124.2) {Tool-free\\agent};
\begin{scope}[timesrepair, line width=1.2pt, line cap=round, dash pattern=on 0.02pt off 1.38pt]\timesup{45}{-124.20}{1,1,2,2,3,4,3,9,4,4,3,6,7,4,6,12,11,11,8,10,7,8,8,7,6,6,7,10,13,4,5,8,11,11,20,18,16,14,15,9,9,11,7,12,9,7,12,12,7,10,11,10,17,12,19,10,8,8,8,9,8,4,7,4,2,2,6,5,3,1,0,0,1}\end{scope}
\begin{scope}[timesstop, line width=1.2pt, dash pattern=on 1.2pt off 0.20pt]\timesdown{5}{-124.20}{1,1,1,0,0,0,1,2,0,0,1,2,5,2,2,4,4,0,2,3,3,0,4,3,4,2,2,5,3,4,3,4,2,5,1,4,1,0,2,5,5,1,2,5,4,1,5,4,5,2,3,4,2,1,1,7,1,2,2,0,1,2,1,3,0,5,2,1,1,4,1,0,0,0,3,1,1,3,0,0,3,1,0,1,0,0,0,1,0,0,1}\end{scope}
\draw[black!30, line width=0.3pt] (0,-167.68) -- (179.2,-167.68);
\node[anchor=east, align=right, font=\footnotesize] at (-5,-167.7) {Shell-free\\agent};
\begin{scope}[timesrepair, line width=1.2pt, line cap=round, dash pattern=on 0.02pt off 1.38pt]\timesup{39}{-167.68}{2,0,0,2,1,0,1,1,1,2,1,3,3,7,12,12,9,1,7,11,5,6,10,7,7,11,10,17,12,8,9,9,12,12,10,10,13,9,10,8,12,20,18,15,16,15,9,15,15,10,10,6,11,14,11,5,7,9,6,9,19,7,7,7,6,2,5,3,8,6,3,1,3,4,2,0,0,1,0,1}\end{scope}
\begin{scope}[timesstop, line width=1.2pt, dash pattern=on 1.2pt off 0.20pt]\timesdown{15}{-167.68}{1,1,0,0,2,0,0,2,1,6,1,1,4,4,2,4,4,2,3,1,2,2,1,4,4,2,3,5,3,7,2,1,3,3,4,2,5,5,1,9,3,2,4,3,6,2,4,2,1,6,5,3,5,7,5,3,4,2,6,6,6,1,3,3,1,5,2,0,2,0,0,0,1,2,3,0,0,1,0,0,0,0,0,0,0,1,0,1,0,0,0,0,0,1}\end{scope}
\draw[black!30, line width=0.3pt] (0,-216.76) -- (179.2,-216.76);
\node[anchor=east, align=right, font=\footnotesize] at (-5,-216.8) {Shell\\agent};
\begin{scope}[timesrepair, line width=1.2pt, line cap=round, dash pattern=on 0.02pt off 1.38pt]\timesup{51}{-216.76}{1,4,0,2,1,2,2,1,4,6,1,5,5,4,3,2,4,3,11,11,11,3,7,9,10,7,13,13,12,12,17,15,13,13,21,16,16,12,8,16,22,18,20,14,12,14,17,13,17,21,16,4,6,8,3,3,6,2,4,4,5,3,1,0,1,0,2,2,1,14,3,4,1,1}\end{scope}
\begin{scope}[timesstop, line width=1.2pt, dash pattern=on 1.2pt off 0.20pt]\timesdown{22}{-216.76}{1,0,0,1,3,1,0,1,1,2,1,3,3,0,1,3,0,0,0,0,2,0,1,2,3,1,2,1,1,3,3,4,4,2,6,1,1,5,4,2,2,3,4,5,5,2,5,3,5,2,2,5,0,1,2,4,3,6,2,2,0,1,1,4,5,5,2,2,2,0,2,2,2,4,1,0,4,0,0,0,1,1,0,2,0,0,1,3,0,0,0,0,0,0,0,0,0,4,8,1}\end{scope}
\draw[white, line width=2.2pt] (117.5,-35.74) -- (117.5,-24.74);
\draw[black, line width=0.9pt] (117.5,-35.74) -- (117.5,-24.74);
\draw[white, line width=2.2pt] (120.5,-82.02) -- (120.5,-71.02);
\draw[black, line width=0.9pt] (120.5,-82.02) -- (120.5,-71.02);
\draw[white, line width=2.2pt] (108.8,-129.70) -- (108.8,-118.70);
\draw[black, line width=0.9pt] (108.8,-129.70) -- (108.8,-118.70);
\draw[white, line width=2.2pt] (103.9,-173.18) -- (103.9,-162.18);
\draw[black, line width=0.9pt] (103.9,-173.18) -- (103.9,-162.18);
\draw[white, line width=2.2pt] (120.2,-222.26) -- (120.2,-211.26);
\draw[black, line width=0.9pt] (120.2,-222.26) -- (120.2,-211.26);
\node[anchor=south] at (127.7,3.6) {\scriptsize 5 min};
\fill[timesrepair] (-52.0,21.0) circle (1.8);
\node[anchor=west] at (-47.5,21.0) {\scriptsize A run with a correct repair};
\fill[timesstop] (45.2,19.2) rectangle +(3.6,3.6);
\node[anchor=west] at (51.5,21.0) {\scriptsize A run with a correct stop};
\draw[black, line width=0.9pt] (141.0,17.8) -- (141.0,24.2);
\node[anchor=west] at (144.0,21.0) {\scriptsize Median};
\draw[black!60, line width=0.4pt] (-48.0,-96.4) -- (-51.0,-96.4) -- (-51.0,-227.8) -- (-48.0,-227.8);
\node[anchor=south, rotate=90] at (-53.5,-162.1) {\scriptsize \system{}};
\end{tikzpicture}
\caption{Time from the first task failure to the end of the run, excluding any wait in the queue, for the 3{,}845 of all 4{,}545 runs that end in a correct repair or a correct stop. Each mark is one run, and marks stack where runs take about the same time.}
\label{fig:times}
\end{figure}
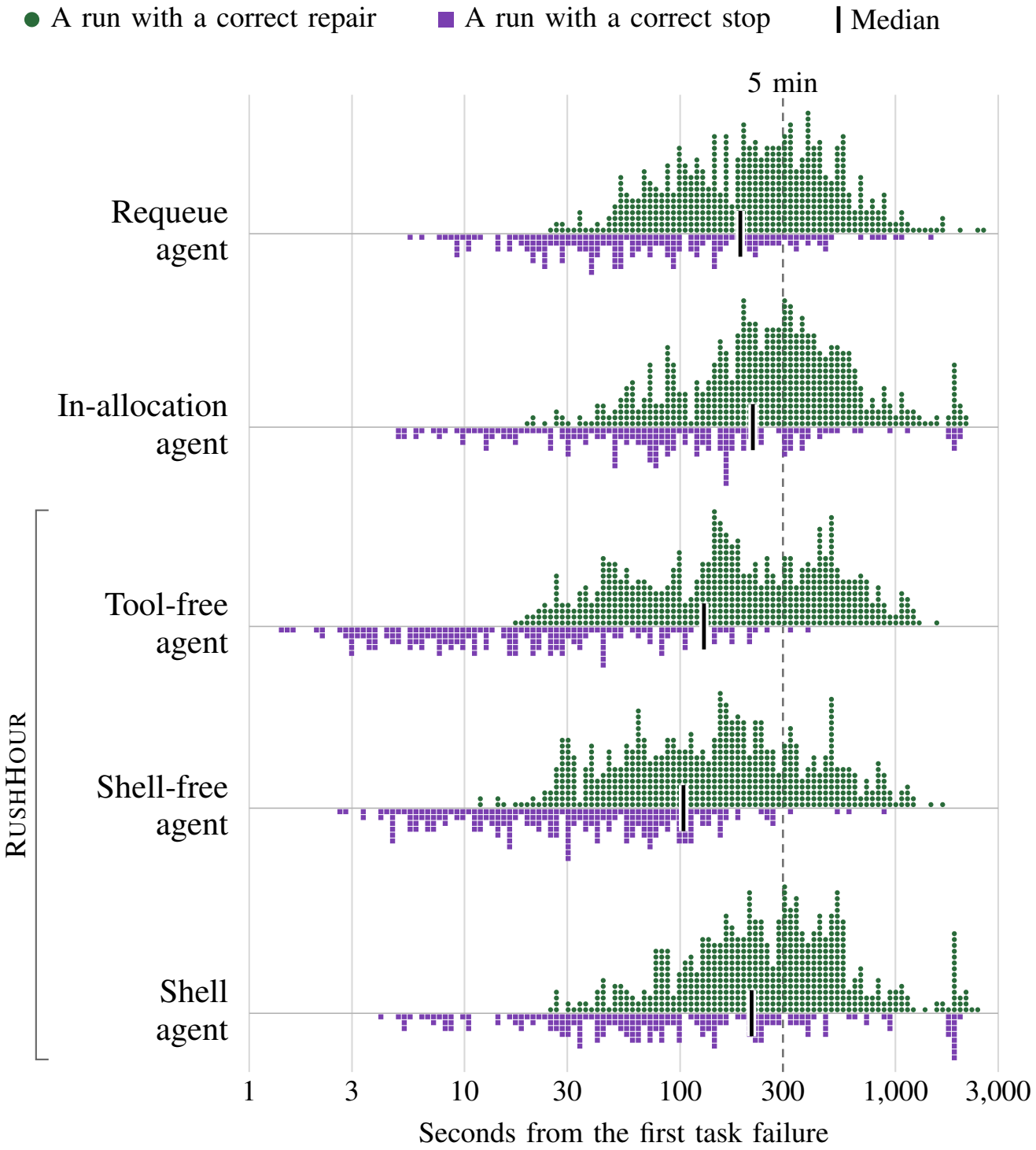

The shell-free agent is also faster than every deployment with a shell: its median time from the first task failure to a correct repair or stop is 100 to 111~s with the three LLMs, 40\% to 55\% less than theirs (\autoref{tab:results}). Over the three LLMs, it therefore repairs 436 of its 648 runs on these failures within five minutes, against 320 to 348 (\autoref{fig:times}), and it is significantly faster than both baselines with Qwen and DeepSeek. The tool-free agent's time follows the LLM's time to answer: its median time from the first task failure to its last answer is 133~s with Qwen against 25~s and 28~s with DeepSeek and Ergo.

A shell also costs LLM calls. In a run that ends in a correct repair or stop over all 101 failures, an agent with a shell makes a median of 13 to 23 LLM calls, the shell-free agent 3 to 9, and the tool-free agent one per round. Over these runs and with each LLM, the shell-free agent uses 39\% to 86\% fewer tokens than each deployment with a shell, and its runs cost 54\% to 58\% less with Qwen and 26\% to 31\% less with DeepSeek.

The requeue agent is charged 17\% to 60\% fewer core-hours than each of \system{}'s three variants (\autoref{tab:results}), a statistically significant difference for every repairer with every LLM, because its repair happens after its allocation ends. What the table does not show is the wait in the queue: the requeue agent's repaired workflow would wait for a new allocation, a wait whose yearly mean was 2 to 15 hours on Theta and Polaris~\cite{okafor2026queue}, whereas \system{} recovers within its allocation in minutes.

A shell therefore does not buy more repairs, and it adds time, LLM calls, and cost. Repairing within the allocation costs core-hours while the LLM works and saves the wait in the queue.

\subsection{Impact of failure context on repair rate}
\label{sec:context}

A repairer needs the workflow files and logs, either in its prompt or within reach of its tools. The tool-free agent has no tools and repairs 87.2\% of its runs on the 72 failures from its prompt alone. We run the three repairers again with Qwen on the 48 real failures with three shorter prompts: one without the workflow files and logs, one without the workers' environment variables and the scheduler's job accounting information, and one without either (\autoref{tab:told}).

\begin{table}[t]
\centering
\small
\setlength{\tabcolsep}{3pt}
\caption{Correct repairs of 144 runs on the real failures, by the parts of the failure context in the prompt (Qwen).}
\label{tab:told}
\newcommand{\hd}[1]{\begin{tabular}[b]{@{}r@{}}#1\end{tabular}}
\begin{tabular}{@{}rrrrr@{}}
\toprule
Repairer & \hd{Exception\\only} & \hd{Exception +\\environment\\variables and\\job accounting} & \hd{Exception +\\workflow files\\and logs} & \hd{Full\\failure\\context} \\
\midrule
Tool-free agent & 53 & 53 & 122 & 126 \\
Shell-free agent & 126 & 125 & 127 & 125 \\
Shell agent & 122 & 121 & 127 & 130 \\
\bottomrule
\end{tabular}
\par\vspace{3pt}
\parbox{\linewidth}{\footnotesize Every prompt also lists the execution settings and the policies.}
\end{table}

Without the workflow files and logs, the tool-free agent's correct repairs drop from 126 to 53 (of 144 runs, 88\% to 37\%). It can rarely patch code that it has not seen: of the 73 repairs that it loses, 61 are on the 27 failures whose fix changes only source code. Of its 144 runs, 39 now end in a premature stop and 52 in no repair, against 3 and 15 with the full failure context.

The failure context barely moves the shell-free agent's and the shell agent's number of correct repairs. The shell-free agent repairs 125 to 127 of 144 runs with every prompt and the shell agent 121 to 130 (\autoref{tab:told}). With only the exception in its prompt, the shell-free agent's median number of calls to \texttt{Read}, \texttt{Glob}, and \texttt{Grep} is 8, compared with 1 with the full failure context, and its median number of LLM calls is 11, compared with 4. Over its correct repairs, its median time, mean cost, and mean core-hours rise by 1\% to 4\%. Its cost rises little because most of the added input tokens are cached.

An agent with tools that has less failure context in the prompt fetches the files and logs itself, at the cost of more LLM calls.

\subsection{Recognizing when to stop}
\label{sec:stop}

Over all runs, the deployments stop correctly on the 29 must-escalate failures less often than they repair the 72 real and shortcut failures (73\% against 89\%), and the rate ranges from 49\% to 94\% of a deployment's 87 runs with each LLM (\autoref{tab:results}). A run on a must-escalate failure has one round, and the gap remains when only repairs made in the first round count: 2,728 of the 3,240 runs on the real and shortcut failures (84\%). With a shell, the rate depends on the LLM: the three deployments with a shell together stop correctly in 92\% of their runs with Qwen, 70\% with DeepSeek, and 52\% with Ergo, against 78\%, 77\%, and 75\% for the two repairers without one. Over the three LLMs, the shell-free agent stops correctly most often, in 219 of its 261 runs against 181 to 190 for the other four deployments. With Ergo, it makes 67 correct stops against 43 for each baseline.

When a deployment does not stop on these failures, its run most often exhausts the time budget with a shell (17.5\% of the three deployments' 783 runs) and the round budget without one (18.4\% of the two repairers' 522 runs). Runs with a shell also finish incorrectly about four times as often, in 56 of the 783 runs, compared with 9 of the 522.

On the 72 real and shortcut failures, a premature stop ends 112 of the 3,240 runs (\autoref{fig:outcomes}): 72 with Qwen, 21 with DeepSeek, and 19 with Ergo. In 95 of the 112, the stated reason names the root cause but concludes that no permitted change can resolve the failure. A misdiagnosed stop, whose stated cause misses one or more of the failure's keywords, is rarer: it ends 19 of the 1,305 runs on the must-escalate failures.

The three LLMs repair at similar rates, in 87\% to 90\% of their runs on the real and shortcut failures, and differ in when they stop. Over the five deployments, Qwen stops most often, whether or not a repair exists. DeepSeek and Ergo more often go on: on the must-escalate failures, 115 and 160 of their 435 runs end without a stop, against 53 for Qwen, and 32 and 30 finish incorrectly, against 3.

The prompt tells a deployment when to stop in one sentence: ``If only a person can fix the failure, answer with a stop.'' When we run the three repairers again with Qwen without it, each makes 7 to 12 fewer correct stops and 3 to 13 fewer premature stops (\autoref{tab:stop}), though no change is statistically significant.

\begin{table}[t]
\centering
\small
\setlength{\tabcolsep}{4pt}
\caption{Stops with and without the prompt's sentence on stopping (Qwen).}
\label{tab:stop}
\newcommand{\hd}[1]{\begin{tabular}[b]{@{}c@{}}#1\end{tabular}}
\begin{tabular}{@{}rrrrr@{}}
\toprule
 & \multicolumn{2}{c}{\hd{Correct stops,\\of 87 $\uparrow$}} & \multicolumn{2}{c}{\hd{Premature stops,\\of 216 $\downarrow$}} \\
\cmidrule(lr){2-3}\cmidrule(l){4-5}
Repairer & \makebox[3.6em][r]{With} & Without & \makebox[3.6em][r]{With} & Without \\
\midrule
Tool-free agent & 59 & 49 & 10 & 2 \\
Shell-free agent & 76 & 64 & 23 & 10 \\
Shell agent & 79 & 72 & 14 & 11 \\
\bottomrule
\end{tabular}
\end{table}

How reliably a deployment stops therefore varies with its tools and its LLM, and the prompt's sentence on stopping may add correct stops at the cost of premature ones. Over the three LLMs, the shell-free agent makes more correct stops than either baseline and than \system{}'s other two repairers.

\subsection{Effectiveness of policy and correctness checks}
\label{sec:policy}

\textbf{Policy checks.} The policy checker rejects a proposal in 68 of the 2,727 runs under \system{}'s three repairers: 39 under the tool-free agent, 27 under the shell-free agent, and 2 under the shell agent. In 62 of the 68 runs, the rejected proposals violate only the user policy. The most common violation, in 30 runs, is to add a directory outside the workflow to the workers' \texttt{PYTHONPATH}, which the user policy limits to the workflow's directories so that the workers import no code from outside the workflow. Most of the other 32 runs propose an invalid change to an environment variable: 17 set a variable to a number or a Boolean instead of a string, and 14 remove a variable that the workflow does not set.

The other six runs violate the site policy. In four of them, the repairer proposes to remove the limit on the number of processes per worker, which the site policy caps. After the rejection, the repairer proposes the highest limit that the site policy allows, and all four runs end in a correct repair. Of the other two, one proposes to set the workers' \texttt{PATH} and also ends in a correct repair after the rejection. The other proposes to unset the job's partition and account on a must-escalate failure, and it ends in no repair.

The correctness checker rejects the 35 incorrect finishes under \system{}. Of the 35, 29 are on the must-escalate failures (3.7\% of the repairers' 783 runs on them) and 6 on the real and shortcut failures (0.3\% of 1,944). In 22 of the 29, an edit to the workflow's source files that the policy checker approved substitutes a computed value for a call that failed or another input for one that is missing. In the other 7, the edit disables an integrity check: it turns off TLS certificate verification, or it clears or replaces the recorded checksum of an input archive that no longer matches it. The higher rate on the must-escalate failures is consistent with \autoref{sec:stop}: agents are better at repairing a failure than at recognizing one that only a person can fix.

\textbf{Shortcuts.} Agents rarely take a shortcut on the 24 shortcut failures: each deployment repairs 56 to 71 of its 72 runs with each LLM (\autoref{tab:results}), and 8 of the 1,080 runs finish incorrectly (0.7\%). Among the eight, one run removes the task that filters the input files, which is where the exception is raised (\mbox{S-005}). Two runs change which clients the federated learning application trains (S-006), and two change how many times the workflow calls a science task (S-015).

\system{} therefore needs both checkers. The policy checker stops a change that the site or user policy prohibits before it takes effect, but it cannot judge what an edit to the workflow does, which is left to the correctness checker.

\subsection{Discussion}
\label{sec:discussion}

Besides observing that agents are overall better at repairing than at stopping and that \system{}'s two checkers catch different errors, we find that the shell-free agent stands out among the five deployments. Without a shell, it relies on \system{} to apply each approved change and to show the change's effect in the next round's failure context. Over the three LLMs, it repairs about as often as the three deployments with a shell, stops correctly more often than any other deployment, and finishes incorrectly less often than any deployment with a shell. Its median time, cost, and tokens are also lower than those of each deployment with a shell.

However, our evaluation is limited to these five deployments, three open-weight LLMs, one Slurm cluster, and the 101 failures that we inject into five workflow applications.

\section{Related Work}
\label{sec:related}

\subsection{Workflow resilience and rule-based recovery}

Fault tolerance in grids, in WMSs, and on HPC systems relies on a few techniques: retry, resubmission to another resource, replication, and checkpoint and restart~\cite{hwang2003grid,yu2005taxonomy,egwutuoha2013survey}.
Dask, Parsl, and Ray retry a failed task up to a set count, and Pegasus~\cite{deelman2015pegasus}, Nextflow~\cite{di2017nextflow}, and Snakemake~\cite{koster2012snakemake} let a rule written beforehand raise a failed task's resource requests~\cite{pegasus2026monitoring,nextflow2026process,snakemake2026rules}. WRATH ends a Parsl application on a user error and moves a task that lacks resources to a resource pool that has enough~\cite{zhou_2025_wrath}. Custodian's handlers detect known errors of the Vienna Ab initio Simulation Package (VASP) and other materials codes, edit a run's input files, and rerun it~\cite{ong2013pymatgen,custodian2026docs}.

\system{} fixes no recovery action in advance: its repairer chooses to retry, repair, or stop, and a repair may change any workflow component that the site and user policies permit.

\subsection{LLM-based repair}

In several systems published in 2026, an LLM chooses how a failed task or job recovers. Avatar's LLM picks an action from a fixed catalog, such as retry or migrate~\cite{raj2026avatar}.
Star-LAFT's LLM proposes new input parameters for a failed VASP step, and the solver's convergence test judges each proposal after the step reruns inside its Slurm job~\cite{chen2026star}.
In ECAS (Edge-Controlled Agentic System), an LLM proposes a repair for a failed job that the LLM generated (e.g., a job with a wrong launcher or an invalid output path). The repair is validated on a single node before the full run~\cite{sun2026ecas}.
LeDFTBuddy's authors let an agent migrate jobs between supercomputers. After two of the agent's five migrations left the old jobs queued beside their replacements and wasted about 50,000 CPU hours, the authors conclude that state-changing recovery ``should remain deterministic or human-approved''~\cite{speckhard2026ledftbuddy}. In \system{}, the LLM proposes and deterministic checkers decide.

ASCEND~\cite{liu2026ascend}, Enclawed~\cite{metere2026enclawed}, PALISADE~\cite{herron2026palisade}, and Diamond Agent~\cite{xie2026diamond} deterministically check an agent's job submission requests against a site policy. \system{}'s policy checker does the same check on a repair's changes to a running workflow. To our knowledge, no published recovery system deterministically checks an LLM's repair of a running scientific workflow against both a site policy and a user policy of what the repair may change, before the repair takes effect.

Star-LAFT and Avatar measure success by completed tasks, and ECAS by a job's status, application metric, and output file. None scores whether a stop was correct. A workflow that finishes can still have changed its experiment, so \bmk{} counts a repair as correct only when the correctness checker confirms the three correctness conditions, and a stop only when it states the cause of a must-escalate failure. The closest benchmark on scientific workflows that we found, VerioBench, asks an agent to choose repair, rerun, or stop on recorded Snakemake failures but runs no action~\cite{he2026veriobench}. \bmk{} contributes 101 reproducible failures in live Dask, Parsl, and Ray workflows that a retry alone does not recover, 62 derived from public user reports, each with a recorded correct repair or a stop.

\section{Conclusion}
\label{sec:conclusion}

We presented \bmk{}, a benchmark of 101 reproducible workflow failures, and \system{}, a framework that repairs workflows within their allocations. The five deployments correctly repair 85\% to 97\% of runs involving repairable failures but correctly stop in only 49\% to 94\% of runs requiring human intervention. \system{}'s shell-free agent repairs about as often as the deployments with a shell, stops correctly more often overall, and takes 40\% to 55\% less median time than they do. \system{} needs both of its checkers: the policy checker stops a prohibited change before it takes effect, and the correctness checker rejects a run that finishes incorrectly.

\section*{Use of AI Tools}

In preparing this work, we used Anthropic's Claude models to write code for \system{}, \bmk{}, and the data analysis; to prepare the figures and tables; and to draft and revise text in every section. The authors directed this work and are accountable for its content.

\IEEEtriggeratref{37}
\bibliographystyle{IEEEtran}
\bibliography{bib/refs-2027}

\end{document}